\documentclass[]{IEEEtran}

\input epsf
\usepackage{graphicx}
\usepackage{url}
\usepackage{multirow}
\usepackage{array}
\usepackage{import}
\usepackage{pgf}
\usepackage{xcolor}
\usepackage{upgreek}
\usepackage{background}
\usepackage[final]{changes}
\usepackage{cancel}
\usepackage{amsmath}

\SetBgScale{1}
\SetBgAngle{0}
\SetBgColor{black}
\SetBgOpacity{1}
\SetBgPosition{current page.north east}
\SetBgHshift{-2cm}
\SetBgVshift{-1cm}

\DeclareRobustCommand*{\IEEEauthorrefmark}[1]{%
  \raisebox{0pt}[0pt][0pt]{\textsuperscript{\footnotesize\ensuremath{#1}}}}

\begin{document}

\title{\LARGE Calibrated Cryogenic Scanning Microwave Microscopy Measurements}
\bibliographystyle{ieeetr}



%
\author{\IEEEauthorblockN{Damien Richert\IEEEauthorrefmark{1}, David Hovančík\IEEEauthorrefmark{1}, Markus Zeier\IEEEauthorrefmark{2}, Floris Braakman\IEEEauthorrefmark{1}, Martino Poggio\IEEEauthorrefmark{1,3}, Johannes Hoffmann\IEEEauthorrefmark{2}} \\
\IEEEauthorblockA{\IEEEauthorrefmark{1}Department of Physics, University of Basel, 4056, Basel, Switzerland} \\
\IEEEauthorblockA{\IEEEauthorrefmark{2}Federal Institute of Metrology METAS, 3084, Bern-Wabern, Switzerland} \\
\IEEEauthorblockA{\IEEEauthorrefmark{3}Swiss Nanoscience Institute, University of Basel, 4056, Basel, Switzerland} \\
}


\maketitle

\begin{abstract}
In this paper, calibrated scanning microwave measurements at liquid helium and as well at room temperature are demonstrated. The instrument is custom built and uses a liquid helium cryostat. The calibration sample consists of gold structures on  a 460\,nm thick membrane.  Resistance measurements  in the ranges of  40\,m$\Omega$ - 150\,m$\Omega$ and 2\,$\Omega$ - 15\,$\Omega$ and capacitance measurements  up to 50\,aF and  in the range 1.2\,fF - 10.7\,fF are demonstrated with corresponding uncertainty calculations.
\end{abstract}

%
\IEEEpeerreviewmaketitle

\pagenumbering{gobble}
\section{Introduction}
Scanning microwave microscopy (SMM) combines an atomic force microscope (AFM) with a vector network analyser (VNA) to probe a sample's local electromagnetic response with sub-micrometer spatial resolution. It is therefore a promising tool for characterizing heterogeneous electronic materials and devices where the relevant length scales are far below those accessible with conventional microwave fixtures. While SMM has been widely used as a qualitative instrument, many applications, including the study of low-loss dielectrics, mesoscopic conductors, and superconducting/quantum devices, require quantitative, traceable measurements of local impedance.
Quantitative SMM generally necessitates a calibration that maps the measured microwave response to the sample reflection coefficient and impedance \cite{Hoffmann_2012,Piquemal_2021}. Extending such calibrated measurements to cryogenic temperatures is particularly challenging: cable and interferometer responses can drift with thermal cycling and the temperature dependence of calibration samples can become a dominant systematic error. Recent work has highlighted the need for robust metrology approaches and well-characterized standards for quantitative SMM \cite{Wit_2023}.

In this paper we present calibrated SMM measurements performed both at room temperature and at liquid-helium temperature. Using an impedance calibration sample, specifically designed for scanning microwave microscopy \cite{LeQuang_2021,LeQuang_2019}, we determine the complex error terms of the measurement chain and demonstrate quantitative imaging of femtofarad-range capacitances and milliohm-to-ohm-range resistances. We further discuss uncertainty extraction from image data and assess calibration transfer between structures, outlining practical limits set by measurement variability and tip-sample contact resistance. As a final step we demonstrate calibration based on tip-sample capacitance in retraction curves. \IEEEpubidadjcol
\section{Experimental setup}
\begin{figure}[h!]
    \center
    \fontsize{7pt}{7pt}
    \def\svgwidth{3in}
    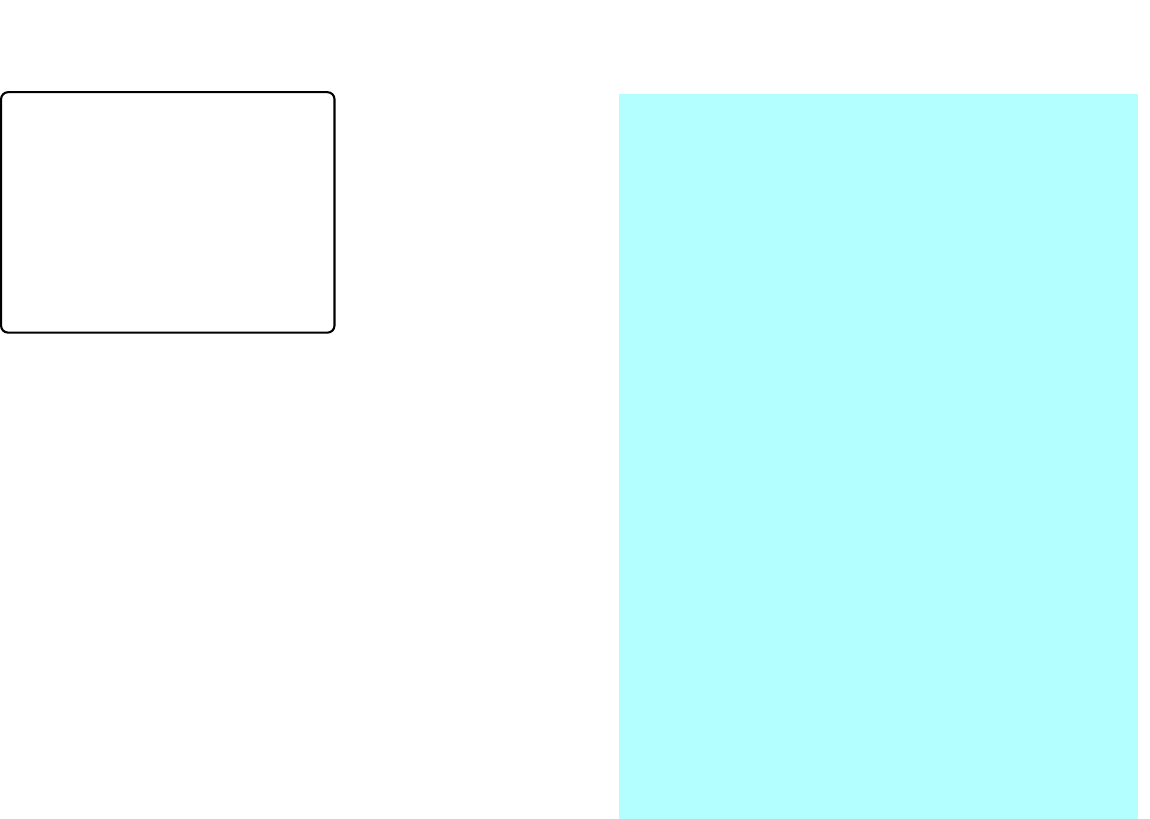
    \caption{\small Schematic of the SMM setup in a liquid helium cryostat.}
    \label{figCryo}
\end{figure}

\begin{figure}[h]
    \center
    \fontsize{7pt}{7pt}
    \def\svgwidth{3in}
    \includegraphics[width=8.4 cm]{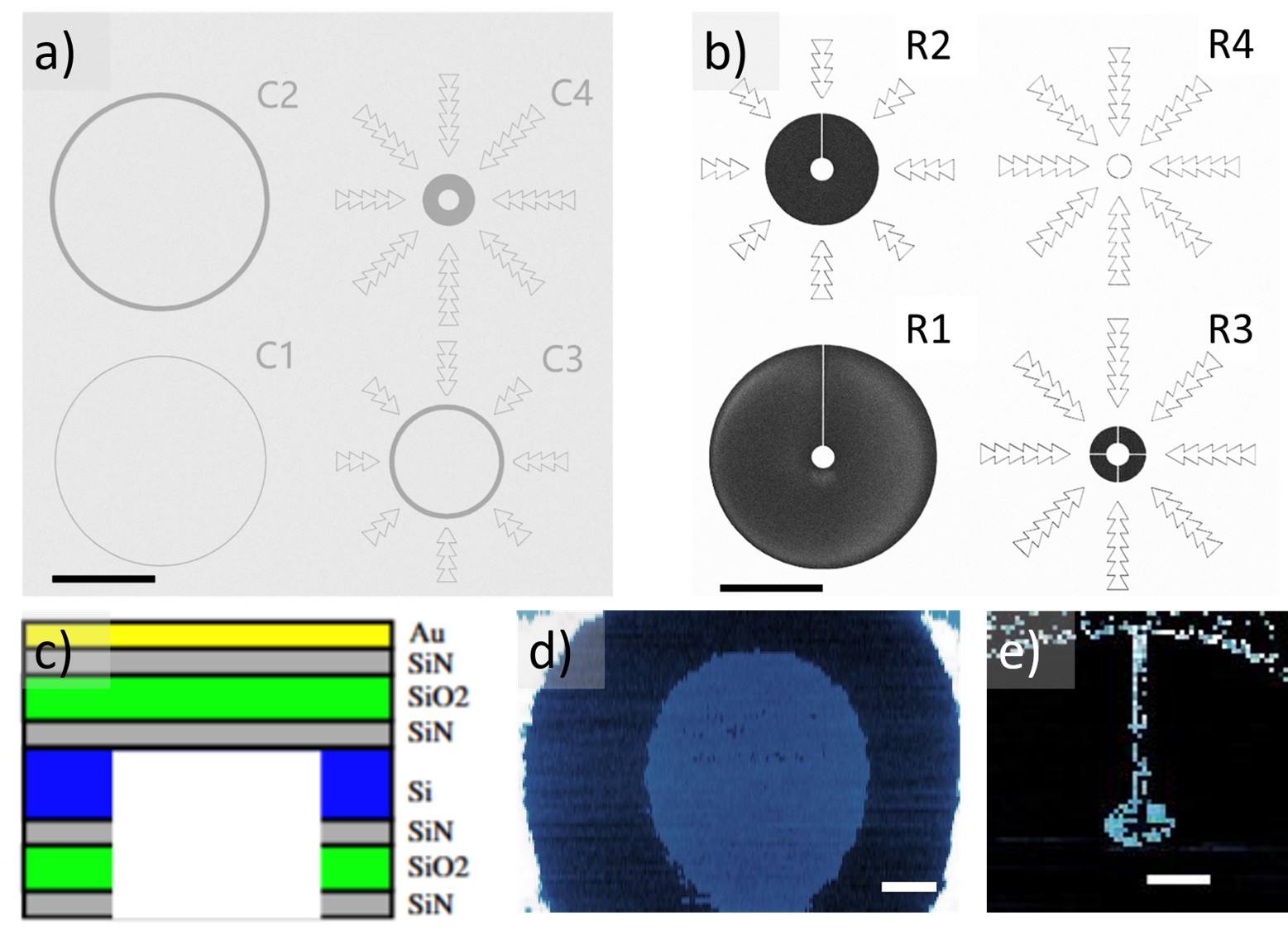}
    \caption{\small SEM images a) and b) of calibration sample, scale bar= 20 $\mu$m, c) schematic of the sample cross-section. d) and e) Real part of $S_{21,m}$ parameter over $C_4$ and $R_2$ acquired at room temperature, scale bar= 1 $\mu$m.}
    \label{figSample}
\end{figure}

The SMM setup used for the experiments is a custom-built system described in Figure \ref{figCryo}. The setup can be regarded as consisting of two building blocks. One is a sample scanner and coarse positioner from \textit{Attocube}, suitable for cryogenic temperatures. The second, considerably more complex part, is the tip, its optical interferometric sensing circuit and its interferometric microwave readout. We start by describing the interferometric optical sensing circuit.
\newline
A \textit{Rocky Mountain Nanotechnology} full platinum iridium AFM tip (RMN 25PtIr300) is glued with silver epoxy to the probe holder which is then attached by two screws to the scanning system and stays in the same position during the whole experiment. A convex lens, without anti-reflection coating, focuses a 1550-nm \textit{Toptica} laser onto the cantilever via a ferrule-terminated optical fiber positioned at its 1.6 mm focal length. The lens and the cantilever then form an interferometric cavity used for the optical readout of the cantilever deflection. The focal distance and lateral position are set by a stack of three single-axis \textit{Attocube} steppers. The laser signal is scrambled using a \textit{Keysight} noise generator (33600A) to reduce the laser coherence length to just above the lens-to-cantilever distance in order to be insensitive to any other optical reflections that may be present along the optical path.
\newline
The microwave signal is sent to the conductive AFM tip through a coaxial SMP connector which is located at the end of a coplanar waveguide (CPW) on the probe holder. At the other end of the CPW, an Aluminium wire bond bridges the gap between CPW and the tip. To improve the sensitivity of the setup \cite{Dargent_2013}, this CPW with connector and tip is part of one arm of an interferometer. To be more precise, this assembly connects to one port of a hybrid coupler through a coaxial cable, while the opposing port is terminated with an open-circuit cable of identical length. The two inputs of the hydrid coupler are connnected to the top of the cryostat (\textit{Cryomagnetics}) by semi-rigid coaxial lines for signal stability and then to the two ports of the VNA (\textit{Rohde \& Schwarz ZNA} 50) through additional cables. The ports are chosen such that the DC path through the hybrid coupler leads to the tip. A bias tee can be added on this input to bring a low-frequency electric signal to the tip, enabling the d$C$/d$z$ mode. The whole scanning probe system is installed inside a vacuum can and is pumped down to $5\times 10^{-6}$ mbar before being loaded to the cryostat.
\newline
The sample studied here is a complete impedance calibration standard for scanning microwave microscopy \cite{LeQuang_2021,LeQuang_2019}. We show measurement capability of the SMM over capacitance and resistance at both cryogenic and room temperature. Figure \ref{figSample} a) and b) show scanning electron microscopy (SEM) images of the capacitances and resistances respectively while c) shows the sample cross-section. The capacitors on the sample are defined between the central gold discs and the surrounding gold ground plane, while the resistances are defined by thin gold bridges connecting the central discs to the ground plane. The structures lie on top of a 460-nm-thick $\mathrm{SiN-SiO_2-SiN}$ membrane. This choice of sample architecture serves two purposes. First, the usage of a very thin membrane limits the influence of material parameters on the standards to a minimum. Second, the dependence of the dielectric constant of $\mathrm{SiO_2}$ on temperature is very low and nearly does not affect the measurement. Especially for capacitors, it is not the material parameters of the substrate that limit the uncertainty \cite{LeQuang_2021}, but rather the dimensional uncertainties of the device. This is of prime importance for usage at cryogenic temperatures. Using the linear thermal expansion coefficient of the $\mathrm{Si_3N_4}$ \cite{Fang_2003} and $\mathrm{SiO_2}$ \cite{White_1963} membrane as a function of temperature, the contraction of the structure occurring while cooling from room temperature to 6.3K was found to be 0.067$\%$ for the $\mathrm{Si_3N_4}$ and 0.128 $\%$ for the $\mathrm{SiO_2}$ and is neglected.
The real parts of $S_{11}$ recorded during a scan at room temperature over $\mathrm{C_4}$ and $\mathrm{R_2}$ are shown in Figure \ref{figSample} d) and e) respectively.
\newline
\section{Methods}
The reflection coefficient of the SMM probe depends on the local impedance ($Z$) via
\begin{equation}
    S_{11}=\frac{Z-Z_0}{Z+Z_0},
    \label{eq: Z from S11}
\end{equation}
where $Z_0=50\, \Omega$ is the reference impedance. This reflection coefficient depends on the measured $S_{21,m}$ according to
\begin{equation}
    S_{21,m}=e_{00}+\frac{e_{01}S_{11}}{1-e_{11}S_{11}}
    \label{eq: solving S11}
\end{equation}
where $e_{00}$, $e_{01}$, and $e_{11}$ represent complex error coefficients \cite{Hoffmann_2012}. While this equation is well known for the case of one-port VNAs, it is also valid for this specific two-port case. In essence, the signal path is unfolded from the one port case, where forward and reverse signal are in the same cable, to the two-port situation, where the forward signal is in one cable and the reverse signal is in another cable. In order to make quantitative measurements, the complex factors $e_{00}$, $e_{01}$, and $e_{11}$ have to be determined. This is done by measurement of at least three different impedances \cite{Hoffmann_2012}. Using Eq. (\ref{eq: Z from S11}) and (\ref{eq: solving S11}), one can assemble the following system
\begin{equation}
    \begin{pmatrix}
        1 & S_{21,m_1}S_{11_1} & S_{11_1} \\
        1 & S_{21,m_2}S_{11_2} & S_{11_2} \\
        \vdots & \vdots & \vdots \\
        1 & S_{21,m_n}S_{11_n} & S_{11_n}
    \end{pmatrix}
    \begin{pmatrix}
        e_{00} \\
        e_{11} \\
        e_{01}-e_{00}e_{11}
    \end{pmatrix}
    =
    \begin{pmatrix}
        S_{21,m_1} \\
        S_{21,m_2} \\
        \vdots \\
        S_{21,m_n}
    \end{pmatrix}
    .
    \label{eq: solving S11 matrix}
\end{equation}
This system can be solved for the complex factors, as $S_{11_i}$ can be computed from the expected impedance from the resistive ($Z=R$) or capacitive ($Z=1/(j\omega C)$) structure. The main contributor to uncertainty is variation in $S_{21,m}$ \cite{Piquemal_2021}. For this reason, the $S_{21,m}$ are extracted from images in the following form
\begin{equation}
    S_{21,m}=E(X)\pm u(X)+j(E(Y) \pm u(Y)),
    \label{eq: 1}
\end{equation}
where E($X$) and E($Y$) are the estimations of the expected real and imaginary components and u($X$) and u($Y$) are the estimated standard deviations supposing gaussian distributed components. To understand the effect of these uncertainties, the calculations are done with $E(S_{21,m})+u(S_{21,m})$ and $E(S_{21,m})-u(S_{21,m})$ and the spread in resulting impedance is the uncertainty. To simplify things further, we assume that u($Y$) and u($X$) have the same value and that the underlying distributions are uncorrelated. How to extract u($X$) and u($Y$) depends on the characteristics of the data, and thus on the type of standards which will be described in the next section.
\section{Results and Discussion}
\begin{figure}[h]
    \center
    \fontsize{7pt}{7pt}
    \def\svgwidth{3in}
    \includegraphics[width=8.4 cm]{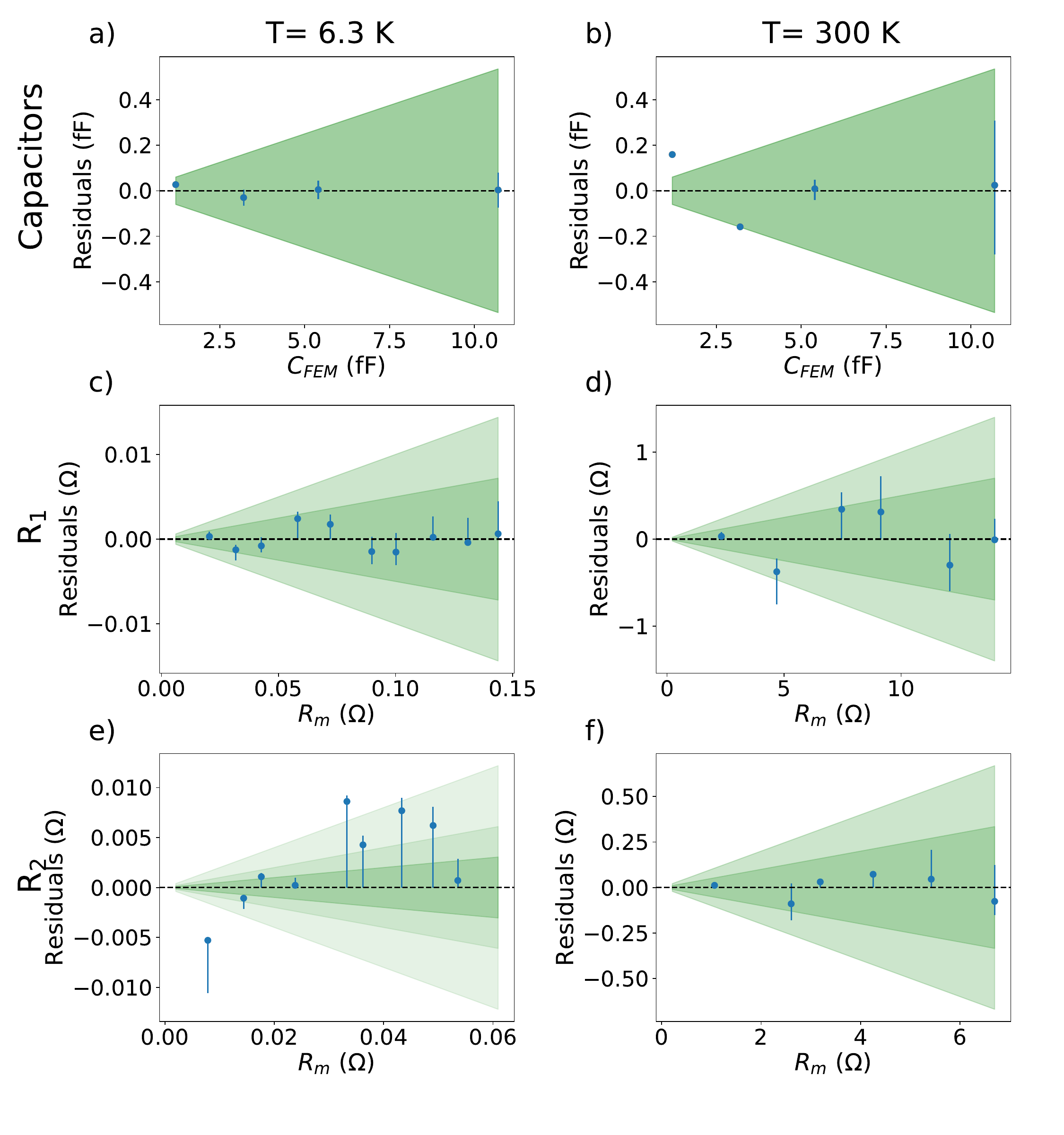}
    \caption{\small Result of overdetermined calibration of the SMM over  the four capacitive structures in a) and b), the first resistor bridge in c) and d), the second resistor bridge in e) and f). Data shown in a),c), and e) were acquired at 6.3K while b),d), and f) were acquired at room temperature. Light green: 20 $\%$ deviation from nominal value, medium green: 10 $\%$, green: 5 $\%$.}
    \label{figSelf_cal}
\end{figure}

\begin{figure}[h]
    \center
    \fontsize{7pt}{7pt}
     \def\svgwidth{3in}
     \includegraphics[width=8.4 cm]{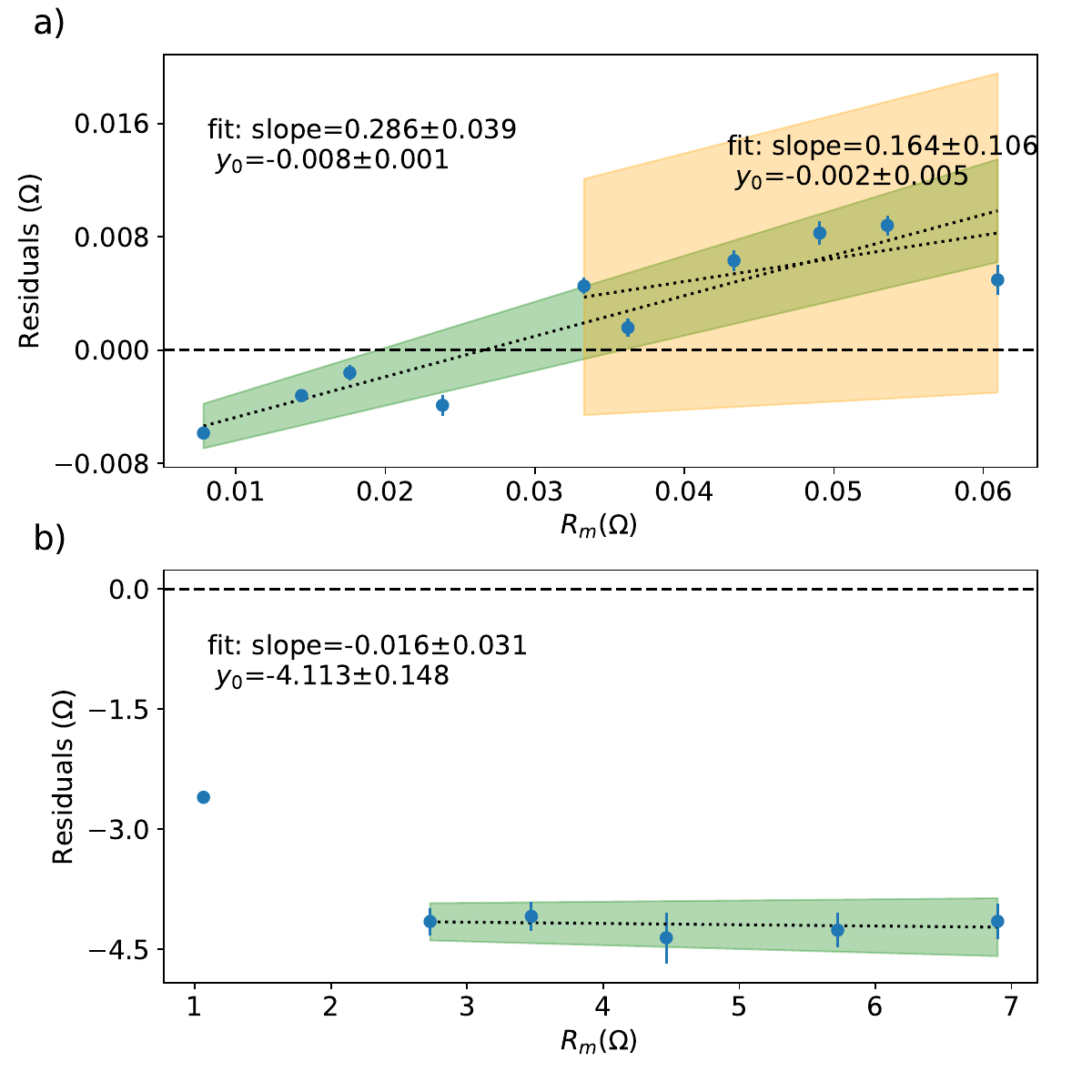}
     \caption{\small Resistance  acquired from $R_2$ using the SMM calibration established from the $R_1$ resistor bridge. Blue: Resistance value obtained from SMM calibration. Measurements of $R_2$ at cryogenic temperature are reported in a) and room temperature measurements  in b). In a), the difference between green fit (all values of $R_2$) and the orange fit (starting at 33 $m\Omega$) shows that the influence of the changing tip-sample resistance is highest at low resistance values. 
     }
    \label{figResistance_Cal}
\end{figure}

\begin{figure}[h]
    \center
    \fontsize{7pt}{7pt}
     \def\svgwidth{3in}
     \includegraphics[width=8.4 cm]{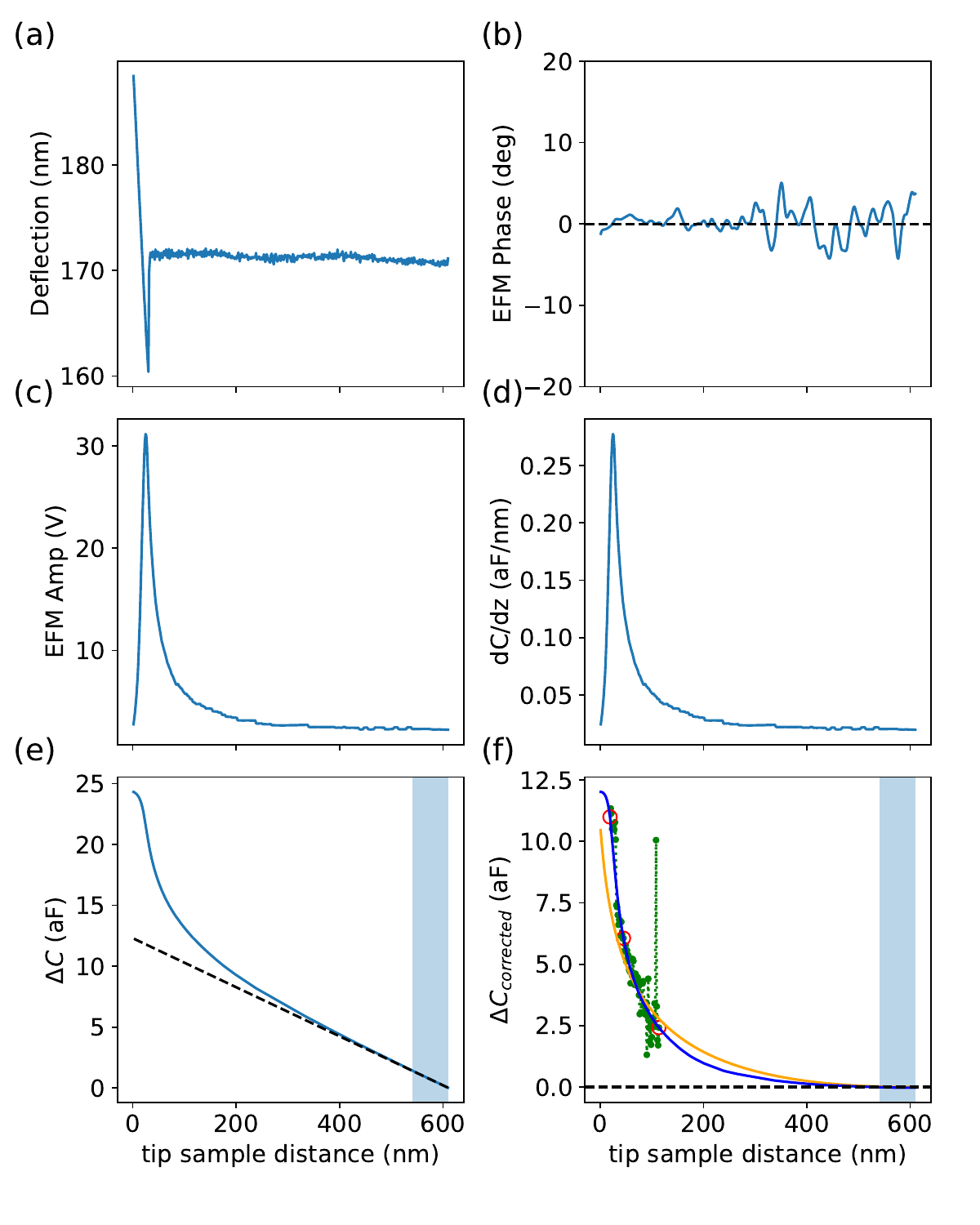}
     \caption{\small EFM based capacitance calibration. All curves are the retract traces of a z-spectroscopy performed over the sample ground plane. a): Cantilever deflection , b) and c): Cantilever oscillation phase and amplitude at 2$\omega$, d): corresponding capacitance gradient for spring constants of $k=0.278$ N/m, e) and f): raw and corrected integration of the capacitance gradient for both spring constants. In f), the blue curve is the experimental $\Delta C$ from EFM, the green dots are the capacitance from the calibrated SMM using the red points as reference and the orange curve is the computed $\Delta C$ from the tip dimension as measured by the SEM}
    \label{figCapacitance}
\end{figure}

SMM scans with the probe in contact with the sample are acquired for all capacitor structures (one scan per capacitor) and of the two largest resistors both at room temperature and at liquid helium temperature. Due to the absence of exchange gas inside the chamber, the sample temperature is 6.2\,K in the liquid helium case. For each temperature, all the scans are taken within one week. The calibration described in the previous section is applied to either the set of capacitors or to one of the two resistor bridges. Regarding the four capacitors, the following values $C_{FEM}=[1.2, 3.2, 5.4, 10.7]\,$fF have been used for an overdetermined calibration. These values have been calculated with finite element modeling (FEM) taking into account the $\mathrm{SiN-SiO_2-SiN}$ sandwich membrane. Compare as well \cite{LeQuang_2021} for results with SiN-only membrane. One can see in Figure \ref{figSample} d) that the variability of $S_{21,m}$ in the central pad is small and for this reason, a simple procedure is used to extract the expected value and associated uncertainty. The real part of the pixels in the central contact are sorted in a histogram and in a first step the outliers are removed with the z-score method. Then, a gaussian is fitted to the data and E($X$) and u($X$) are determined. The pixels in the range E($X$)-u($X$) to E($X$)+u($X$) are selected for the extraction of the imaginary part. A new gaussian fit is performed on the imaginary part of these selected pixels to obtain E($Y$). In a final step, the uncertainties are propagated to the impedances. Figure \ref{figSelf_cal} a) and b) report the residuals of the overdetermined calibration using the four capacitors at cryogenic and room temperature respectively.
It should be noted that the highest residuals are associated with the smallest capacitor (1.2 fF). They are below 3$\%$ in the cryogenic measurements, while they are 12.5$\%$ in the room-temperature measurements. This large increase can be explained by the different experimental conditions affecting the measurement instrument, e.g.\ scan window and temperature variability and possible deterioration of the wire bond contact during warm-up. A second factor for this large increase in devation is the temperature dependence of the loss tangent of SiN and $\mathrm{SiO_2}$. The simulation conducted to determine the capacitances assumed lossless materials which is closer to reality at cryogenic temperature \cite{LeQuang_2021}.
\newline
The resistances are scanned with the fast axis normal to the bridge. In these scans (Figure \ref{figSample}.e), it is visible that the contact resistance between tip and sample plays a crucial role in the resistance measurement. In fact, the tip-sample contact has a direct influence on the measured value  
\begin{equation}
    R_{\mathrm{meas}}=R_{\mathrm{sample}}+R_{\mathrm{contact,sample}}.
\end{equation}
Here $R_{\mathrm{sample}}$ is the resistance of the sample and $R_{\mathrm{contact,sample}}$ is the tip-sample resistance. 
When looking at the values of the pixels, it should be noted that we can divide them into two groups: one, which has values correlating strongly with their location along the bridge, and a second group with values nearly independent of their location. This can be understood using Eq. 5. Pixels exhibiting position-independent values are assumed to have poor electrical tip-sample contact. As a result, changes in $R_{\mathrm{sample}}$ have a negligible effect relative to the dominant contact resistance $R_{\mathrm{contact,sample}}$. On the other hand, the group of pixels dependent on location have a small $R_{\mathrm{contact,sample}}$ which makes it possible to see the change in $R_{\mathrm{sample}}$. For the resistance calibration, we want not just good contact but the pixel with the lowest contact resistance $R_{\mathrm{contact,sample}}$ in order to minimize uncertainties. There is only one pixel with the best electrical contact. The demand for the lowest $R_{\mathrm{contact,sample}}$ is the reason why the statistical method used previously to identify well in-contact pixels cannot be applied here. In order to tackle this challenge, we treat the data as described below.\newline
The bridge area is subdivided into 10 (6) windows along the direction of the bridge at cryogenic (room) temperature. A filling parameter of each window is computed corresponding to the ratio of in-contact pixels over the total number of pixels. This parameter is used in a bootstrap-like statistical analysis \cite{Engelkes_2005}. An amount of pixels equal to the amount of in-contact pixels is sampled from all pixels in a window. This is done several times for each window. In theory, for each of these samplings, the pixel associated with the highest or lowest value on the major axis of their distribution has to be chosen as it corresponds to the lowest contact resistance. For simplicity, the pixel with the highest real value was chosen in our case, as the major axis was nearly parallel to the real axis and the direction of better contact was established from comparing out-of-contact pixels with in-contact pixels. These chosen pixels are fitted with a Gaussian distribution, which results in expected value and standard deviation of one window. Similarly to the capacitor case, the pixels considered for the real part values are used to compute $Im(S_{11})$. For calibration, the model resistance value is computed from the temperature dependent resistivity $\rho$ of the gold bridge and the pixel's location inside each window $R_m=\rho L/S$, where $L$ is the distance between the tip and the ground plane along the bridge's direction and $S$ is the bridge cross-section area. As can be seen in Figure \ref{figSelf_cal} c) - f), the residuals are within 10$\,\%$ of the nominal resistance value in the $\mathrm{R_1}$ structure at both temperatures and for the $\mathrm{R_2}$ structure at room temperature. An increased error margin of 20$\,\%$ applies for the $\mathrm{R_2}$ result at cryogenic temperature if we exclude the smallest resistance value (1.96 m$\Omega$) because of the tip-contact resistance being dominant for small values.\newline
To come closer to real-world applications, with the calibration holding at different times and sample locations, we apply the SMM calibration performed on one set of structures to another set. The test structure impedance should overlap with those of the calibration structure. In our case, this means that $R_2$ is the test structure and $R_1$ is the reference structure. The result of this evaluation is shown in Figure \ref{figResistance_Cal}.
It should be noted that the measurements performed at cryogenic temperature show a clear linear increase in the residuals as a function of the expected resistance with a slope of $0.286 \pm 0.039$. in Figure \ref{figSelf_cal}.e) where an overdetermined calibration is performed, the same data set shows a significant increase in the slope of the residuals for the expected resistance value below 30 $m\Omega$. Keeping this in mind, we now only consider in Figure \ref{figResistance_Cal} a) the data points above this value. This results in a nearly constant behavior for the residuals with a slope of $0.164\pm0.106$. It should also be noted that there is a constant offset of $2\,m\Omega\pm 5\,m\Omega$, one order of magnitude lower than the considered resistances, which can be explained by a variation of the tip-sample contact resistance in series with the sample resistance
\begin{equation}
    R_{meas}=R_{sample}+R_{contact,sample}-R_{contact,cal}.
\end{equation}
Here $R_{contact,sample}$ refers to the tip sample contact on $\mathrm{R_2}$ whereas $R_{contact,cal}$ refers to the tip sample contact on $\mathrm{R_1}$. Note that the constant offset interval ($2\,m\Omega\pm 5\,m\Omega$) contains positive and negative values. Positive values indicate that the contact resistance was lower on the calibration standard than on the sample, while negative values indicate the opposite.
At room temperature the deviations are within $-4.34\,\Omega \pm 0.24\,\Omega$ from the expected values. Note that this is of the same order of magnitude as the measured resistances. Contact resistance scales with the material conductivity which is temperature dependent. In the future, the stability of contact resistance could be improved by implementing peak force mode imaging to ensure that the same contact force is applied at each pixel \cite{Vazirisereshk_2021}.\newline
The calibration sample enables quantitative measurement of resistances in the range of 40 m$\Omega$ - 150 m$\Omega$ at cryogenic temperatures and 2$\Omega$ - 15$\Omega$ at room temperature and capacitances ranging from 1.2 to 10.7 fF. For smaller capacitance values, another calibration method based on electrostatic force microscopy (EFM) can be used, where the evaluated quantity is the gradient of tip-sample capacitance \cite{Gramse_2014}. Results from this calibration are shown in Figure \ref{figCapacitance}.
\newline
In this mode, first established in \cite{Fumagalli_2007,Gramse_2014}, a low frequency electric voltage is applied to the tip. The potential difference between the tip and the sample is then given by \cite{Girard_2001}
\begin{equation}
    V=(V_{\mathrm{cp}}+V_{\mathrm{DC}})+V_{0}sin(\omega\mathrm{t}),
\end{equation}
where $V_{\mathrm{cp}}$ is the contact electric potential, and $V_0$ is the amplitude of the applied AC voltage. The electrostatic force felt by the tip $F_{\mathrm{es}}$ is given by
\begin{equation}
    \begin{split}
        F_{es}=F_{DC}(V_{cp},V_{DC},V_0,\frac{dC}{dz}) +\\F_{\omega}(V_{cp},V_{DC},V_0,\frac{dC}{dz}) + F_{2\omega}(V_0,\frac{dC}{dz}),
    \end{split}
\end{equation}
where $F_{\mathrm{DC}}$ is the constant component, $F_{\omega}$ is the first harmonic and $F_{2\omega}$ is the second harmonic. It should be noted that $F_{2\omega}$ depends only on the amplitude of the AC voltage and the capacitance gradient as  
\begin{equation}
    F_{2\omega}=-\frac{V_0^2\mathrm{cos}(2\omega t)}{4}\frac{\mathrm{d}C}{\mathrm{d}z}
\end{equation}
The force $F_{2\omega}$ is directly linked to the cantilever motion at the corresponding frequency by 
\begin{equation}
    F_{2\omega}=k\cdot D_c,
\end{equation}
where $k$ is the cantilever spring constant and $D_c$ is its deflection read by the calibrated interferometric optical system. A lock-in amplifier (\textit{Zurich Instruments} MFLI) referenced to a frequency corresponding to $2\omega$ is used to record the cantilever oscillation amplitude and phase with respect to the AC voltage applied to the tip. It is then possible to obtain a capacitance gradient curve by performing this measurement along an approach-retract curve. The time constant (90\,ms) of the lock-in amplifier is set large enough to return a constant phase over the whole measurement. To convert the cantilever oscillation amplitude to the electrostatic force, one needs its spring constant. We extract it by thermal noise measurements $(k=0.277\pm0.003)\,N/m$ \cite{Paolino_2009}. Using Eq. 10., the cantilever displacement is then converted into the force $F_{2\omega}$ and then to the capacitance gradient, which -- in turn -- can be integrated. The last step serves to correct for the contribution of the mesoscopic part of the AFM probe (cantilever and chip) by subtracting the linear part of the integrated curve \cite{Gramse_2014}. Simultaneously to the EFM calibration, the $S_{21m}$ parameter is recorded by the VNA. A calibration is performed using three capacitance values from the EFM as reference.
The used AFM tip was later imaged in an SEM and a numerical simulation was performed to compute the tip-sample capacitance from the tip geometry. A good agreement is found between the computed (orange curve) and the measured (blue curve) $\Delta C$ (Fig. \ref{figCapacitance}.f).
\section{Conclusion}
Here, we demonstrate measurement capabilities of our SMM over micrometer sized capacitors and resistors with a controlled uncertainty at room and cryogenic temperatures. The validity of the calibration is then evaluated by measuring one part of the calibration sample by the SMM calibrated on a different part. A constant offset between measured and expected value is observed and can be explained by a difference in the tip-sample contact resistance. We also extend the capacitance measurement towards values below 50 aF by acquiring capacitance gradient curves using EFM z-spectroscopy.
\section*{Data availibility statement}
All data that support the findings of this study are included within the article.
\section*{Acknowledgements}
This work is financed through the project 23FUN07 QuAHMET. The project 23FUN07 QuAHMET has received funding from the European Partnership on Metrology, co-financed from the European Union’s Horizon Europe Research and Innovation Programme and by the Participating States. We acknowledge the support of the the Canton Aargau and the Swiss National Science Foundation via the NCCR SPIN.

\bibliography{references}

\end{document}